\documentclass[aps,prd,amsmath,amssymb,superscriptaddress,preprintnumbers,twocolumn,nofootinbib,10pt]{revtex4-1}
\pdfoutput=1
\usepackage{graphicx}
\usepackage{subfigure}
\usepackage{dcolumn}
\usepackage{bm}
\usepackage{amssymb}
\usepackage{latexsym}
\usepackage{booktabs}
\usepackage{amsmath}
\usepackage{multirow}
\usepackage{url}
\usepackage{footnote}
\usepackage{float}
\usepackage{threeparttable}
\usepackage[colorlinks=true,linkcolor=blue,citecolor=blue]{hyperref}
\usepackage[bottom]{footmisc}

\usepackage[normalem]{ulem}
\usepackage{color}
\usepackage{array}
\usepackage{enumerate}
\usepackage{adjustbox}
\usepackage{makecell}
\usepackage{diagbox}
\usepackage{epstopdf}
\usepackage{epsfig}
\usepackage{longtable}
\usepackage{supertabular}
\usepackage{algorithm}
\usepackage{pifont}
\usepackage{algorithmic}
\usepackage{changepage}
\usepackage{setspace}
\begin{document}
\title{Prospects for constraining emergent dark energy models with 21 cm intensity mapping surveys}

\author{Yong-Zhi Wan}\email{wanyongzhi@mails.neu.edu.cn}
\affiliation{Liaoning Key Laboratory of Cosmology and Astrophysics, College of Sciences, Northeastern University, Shenyang 110819, China}

\author{Jun-Da Pan}\email{junda.pan@unito.it}
\affiliation{Dipartimento di Fisica, Università degli Studi di Torino, Via P. Giuria 1, 10125 Torino, Italy}
\affiliation{INFN-Sezione di Torino, Via P. Giuria 1, 10125 Torino, Italy}

\author{Guo-Hong Du}\email{duguohong@stumail.neu.edu.cn}
\affiliation{Liaoning Key Laboratory of Cosmology and Astrophysics, College of Sciences, Northeastern University, Shenyang 110819, China}

\author{Tian-Nuo Li}\email{litiannuo@ucas.ac.cn}
\affiliation{School of Fundamental Physics and Mathematical Sciences, Hangzhou Institute for Advanced Study, UCAS, Hangzhou 310024, China}
\affiliation{Liaoning Key Laboratory of Cosmology and Astrophysics, College of Sciences, Northeastern University, Shenyang 110819, China}

\author{Yi-Min Zhang}\email{zhangyimin@stumail.neu.edu.cn}
\affiliation{Liaoning Key Laboratory of Cosmology and Astrophysics, College of Sciences, Northeastern University, Shenyang 110819, China}

\author{\\Jing-Fei Zhang}\email{jfzhang@mail.neu.edu.cn}
\affiliation{Liaoning Key Laboratory of Cosmology and Astrophysics, College of Sciences, Northeastern University, Shenyang 110819, China}

\author{Xin Zhang}\thanks{Corresponding author}\email{zhangxin@neu.edu.cn}
\affiliation{Liaoning Key Laboratory of Cosmology and Astrophysics, College of Sciences, Northeastern University, Shenyang 110819, China}
\affiliation{MOE Key Laboratory of Data Analytics and Optimization for Smart Industry, Northeastern University, Shenyang 110819, China}
\affiliation{National Frontiers Science Center for Industrial Intelligence and Systems Optimization, Northeastern University, Shenyang 110819, China}

\begin{abstract}
21 cm intensity mapping (IM) can simultaneously probe cosmic expansion and structure growth, providing an important observational approach to exploring the nature of dark energy. In this work, we investigate the potential of 21 cm IM surveys with SKA1-Mid, two configurations of the FAST core array, and the future full-scale Tianlai cylinder array for constraining emergent dark energy models. We find that the constraints on the Hubble constant $H_0$ and the matter density parameter $\Omega_{\rm m}$ from Tianlai in the $\Lambda$CDM and phenomenologically emergent dark energy models are comparable to those from the CMB+DESI+PantheonPlus data, while FAST+$24\times40$ m gives the tightest constraints on these two parameters among the four surveys in the generalized emergent dark energy and metastable emergent dark energy (MEDE) models with additional degrees of freedom in dark energy. In particular, in the MEDE model, FAST+$24\times40$ m can constrain the amplitude of the dark energy equation of state evolution to a precision of $\sigma(\Delta)=0.157$, comparable to that from the CMB+DESI+PantheonPlus data. In addition, Tianlai gives the tightest constraints on $\sigma_8$ among the four surveys. Our study demonstrates the great potential of future 21 cm IM surveys for precisely measuring cosmological parameters and exploring the nature of dark energy.
\end{abstract}

\maketitle

\section{Introduction}\label{sec:intro}
Observations of type Ia supernova (SN) revealed the late-time accelerated expansion of the universe~\cite{SupernovaSearchTeam:1998fmf,SupernovaCosmologyProject:1998vns}, indicating the presence of an unknown energy component with negative pressure, namely dark energy~\cite{Peebles:2002gy}. The $\Lambda$CDM model describes dark energy as a cosmological constant with an equation of state (EoS), $w=-1$, and successfully accounts for the cosmic microwave background (CMB), baryon acoustic oscillation
(BAO), and a range of geometrical distance measurements~\cite{SDSS:2005xqv,Planck:2018vyg}. However, as observations have become more precise, $\Lambda$CDM faces several observational challenges. On the one hand, the Hubble constant $H_0$ inferred from early-universe Planck CMB data within $\Lambda$CDM differs by about $5\sigma$ from the value measured by SH0ES using the local distance ladder~\cite{Planck:2018vyg,Riess:2021jrx}, a discrepancy known as the Hubble tension~\cite{Li:2013dha,Zhao:2017urm,Verde:2019ivm,Guo:2018ans,Poulin:2018cxd,Vagnozzi:2019ezj,DiValentino:2020zio,DiValentino:2021izs,Shah:2021onj,Vagnozzi:2021gjh,Gao:2021xnk,Perivolaropoulos:2021jda,Schoneberg:2021qvd,Abdalla:2022yfr,DiValentino:2022fjm,Lee:2022gzh,Kamionkowski:2022pkx,Hu:2023jqc,Vagnozzi:2023nrq,Bernui:2023byc,Giare:2023xoc,Giare:2024akf,Jiang:2025ylr,Pedrotti:2024kpn,Pedrotti:2025ccw,Pedrotti:2026dwj,Du:2026qtq,Cai:2026swf,Schoneberg:2026vaf,Du:2025csv,Du:2026ktt}. On the other hand, analyses using recent BAO measurements from the Dark Energy Spectroscopic Instrument (DESI), together with CMB and SN data, suggest that the dark energy EoS may evolve with time and cross $w=-1$ at late times~\cite{DESI:2025zgx,Li:2025vuh,Cai:2025mas,Li:2026asg,Anchordoqui:2026hys,Zhang:2026zbs,Giare:2026oti}.

These observational challenges have stimulated extensive discussions on the Hubble tension and the nature of dark energy~\cite{Boisseau:2000pr,Chevallier:2000qy,Li:2004rb,Huang:2004wt,Zhang:2005hs,Zhang:2005yz,Zhang:2005kj,Zhang:2006qu,Zhang:2007sh,Zhang:2009un,Zhang:2014nta,Zhang:2015rha,Cai:2015emx,Wang:2016lxa,Feng:2016djj,Guo:2015gpa,Yao:2017enb,Guo:2018gyo,Feng:2019jqa,DiValentino:2019jae,Yin:2023srb,Yao:2023qve,Wang:2024vmw,Li:2024qso,Giare:2024smz,CosmoVerseNetwork:2025alb,Kochappan:2024jyf,Li:2024qus,Liu:2025evk,Chaussidon:2025npr,Pang:2025lvh,Li:2025ula,Li:2025dwz,Jiang:2025ylr,Li:2025vuh,Song:2025bio,Xu:2026sbw,Zhang:2025lam,Bella:2026zuk,Yin:2026gss,Wang:2024dka,Li:2025owk,Li:2026xaz,Pan:2025qwy,Wang:2025znm,Wang:2026wrk,Wu:2025vrl,Li:2026hwq,Liu:2026xfl,Giare:2026opg,Colgain:2026ryf,Wang:2026xws,Li:2025vqt,Jiang:2026cqh,Mukherjee:2026lnb}. In particular, \citet{Li:2019yem} proposed the phenomenologically emergent dark energy (PEDE) model, in which the dark energy density is negligible in the early universe and emerges rapidly at late times, providing an effective way to alleviate the Hubble tension. However, the PEDE model has a fixed amplitude for the dark energy EoS and is restricted to phantom behavior. Therefore, the generalized emergent dark energy (GEDE)~\cite{Li:2020ybr} and metastable emergent dark energy (MEDE)~\cite{Li:2026hwq,Liu:2026xfl} models with additional degrees of freedom have been considered~\cite{Li:2020ybr,Hernandez-Almada:2020uyr,Yang:2020ope,Yang:2021eud,DiValentino:2021rjj,Alestas:2021luu,Yang:2022kho,Li:2025eqh}. In particular, the MEDE model directly parameterizes the dark energy EoS with two free parameters, allowing for a flexible description of various dynamical behaviors of dark energy. Recent studies in light of the DESI data have shown that the MEDE model can effectively capture the dark energy dynamics indicated by DESI and is favored by current cosmological observations~\cite{Li:2026hwq}. Therefore, precise measurements of the cosmic expansion history and the growth of large-scale structure with cosmological surveys are crucial for testing these dark energy models~\cite{Weinberg:2013agg}.

BAO and redshift-space distortions (RSD) are two key late-universe probes of cosmic geometry and structure growth. BAO use the characteristic scale left by acoustic oscillations in the early baryon--photon fluid as a standard ruler~\cite{SDSS:2005xqv} to measure the angular diameter distance $D_A(z)$ in the transverse direction and the Hubble parameter $H(z)$ in the radial direction~\cite{Seo:2003pu}. RSD probe the growth of large-scale structure through $f\sigma_8(z)$~\cite{Guzzo:2008ac}, using the anisotropy of galaxy clustering along the line of sight induced by peculiar velocities~\cite{Kaiser:1987qv}. Current BAO and RSD measurements rely mainly on optical galaxy redshift surveys such as SDSS~\cite{eBOSS:2020yzd} and DESI~\cite{DESI:2025zgx}. However, conventional optical surveys must resolve individual galaxies and measure their spectra. At higher redshifts, target galaxies become fainter and their number density decreases, so that longer exposures are required and shot noise limits the measurements. By contrast, neutral hydrogen (H\,{\sc i}) 21 cm intensity mapping (IM) measures fluctuations in the total 21 cm brightness temperature within a relatively large angular resolution element, without resolving individual galaxies~\cite{Loeb:2008hg}. After reionization, neutral hydrogen resides mainly in galaxies, and the observed frequency of the 21 cm line corresponds directly to redshift~\cite{Bagla:2009jy}. Thus, 21 cm IM provides an important means of surveying large cosmological volumes~\cite{Chang:2007xk,Loeb:2008hg,Bagla:2009jy,Battye:2012tg,Bull:2014rha,Xu:2014bya,Santos:2015gra,Villaescusa-Navarro:2018vsg,Zhang:2019dyq,SKA:2018ckk,Zhang:2019ipd,Xu:2020uws,Jin:2020hmc,Zhang:2021yof,Jin:2021pcv,Wu:2021vfz,Ni:2022kxn,Zhang:2021tcl,Costa:2021jsk,Wu:2022jkf,Zhang:2023gaz,Gao:2022xdb,Li:2023zer,Pan:2024xoj,Pan:2025hbr,Ostergaard:2024brd,Song:2026mqf,Wang:2026mdr}.

In recent years, 21 cm IM has made progress in both observations and data analysis. Early observations with the GBT detected the cosmological H\,{\sc i} signal at $z\simeq0.8$ by cross-correlating 21 cm brightness temperature maps with an optical galaxy survey~\cite{Chang:2010jp}. Parkes, MeerKAT, and CHIME subsequently detected H\,{\sc i} through cross-correlations over several redshift intervals~\cite{Anderson:2017ert,Cunnington:2022uzo,CHIME:2022kvg}. Measurements of the auto-power spectrum, which do not require an external galaxy sample, have also made progress~\cite{Switzer:2013ewa}. The CHIME Collaboration reported a detection of the 21 cm signal in auto-correlation at $z\simeq1$~\cite{CHIME:2025cee}, and the MeerKLASS Collaboration used MeerKAT to measure the H\,{\sc i} auto-power spectrum on cosmological scales~\cite{MeerKLASS:2026ztn}. The FAST and Tianlai Pathfinder have also gained experience in instrumental calibration, foreground removal, and power spectrum analysis~\cite{Tianlai:2020ktq,Li:2023zer}. 

For the next generation of precision cosmology, several radio telescopes are under construction or planned, including the SKA~\cite{SKA:2018ckk}, HIRAX~\cite{Newburgh:2016mwi}, CHORD~\cite{Vanderlinde:2019tjt}, BINGO~\cite{Wuensche:2018alk}, the FAST core array~\cite{Pan:2024xoj}, and the full-scale Tianlai cylinder array~\cite{Xu:2014bya}. The observing mode, dish diameter, and frequency coverage of a radio telescope determine the scales and redshifts accessible to a 21 cm survey~\cite{Bull:2014rha}. In single-dish mode, the diameter of each dish sets the angular resolution~\cite{Battye:2012tg}. For a cylindrical interferometer, the range of accessible transverse scales depends on the distribution of baselines~\cite{Xu:2014bya}. Therefore, it is important to explore the potential of these 21 cm surveys to probe the dynamical nature of dark energy and to compare the expected performance of different radio telescopes.

In this work, we consider four 21 cm IM survey configurations: SKA1-Mid, the FAST core array with 6 or 24 auxiliary 40-m dishes, and the future full-scale Tianlai cylinder array. We first use the Fisher matrix of the 21 cm power spectrum to forecast the precision of $D_A(z)$, $H(z)$, and $f\sigma_8(z)$ in each redshift bin. We then use the mock measurements from each survey to forecast the expected precision of cosmological parameters in the $\Lambda$CDM, PEDE, GEDE, and MEDE models, and compare the results with those obtained from the current high-precision combination of CMB, DESI DR2 BAO, and PantheonPlus SN data.

We adopt a spatially flat $\Lambda$CDM fiducial cosmology with $H_0=67.3~\mathrm{km\,s^{-1}\,Mpc^{-1}}$, $\Omega_{\rm m}=0.317$, $\Omega_{\rm b}=0.0495$, $\sigma_{8}=0.812$, and $n_s=0.965$, and fix the sum of neutrino masses to $\sum m_\nu=0.06~\mathrm{eV}$~\cite{Planck:2018vyg}. The paper is organized as follows. Section~\ref{sec:methods} presents the 21 cm IM formalism, cosmological models, and statistical methods. Section~\ref{sec:results} discusses the relative errors on the observables and the cosmological parameter constraints. Section~\ref{sec:conclusions} summarizes our conclusions.

\section{Theory and methods}\label{sec:methods}

\subsection{21 cm signal}\label{sec:signal}
In the post-reionization universe, neutral hydrogen resides mainly in dense, self-shielded gas~\cite{Bagla:2009jy}. The 21 cm IM technique measures the total emission from neutral hydrogen within an angular resolution element and converts it to a brightness temperature. Fluctuations in this temperature across the sky and in frequency trace the matter distribution. In the limit of small optical depth, the mean brightness temperature can be written as~\cite{Bull:2014rha}
\begin{equation}\label{eq:1}
\bar T_{\rm b}(z)=\frac{3 h_{\rm P}c^3 A_{10}}{32\pi k_{\rm B}m_{\rm p}\nu_{21}^2}\frac{(1+z)^2}{H(z)}\,\Omega_{\rm HI}(z)\rho_{\rm c,0}.
\end{equation}

Here, $h_{\rm P}$, $c$, $k_{\rm B}$, and $m_{\rm p}$ are Planck's constant, the speed of light, Boltzmann's constant, and the proton mass, respectively. The spontaneous emission coefficient of the H\,{\sc i} hyperfine transition~\cite{Pritchard:2011xb} is $A_{10}$, the rest frequency of the line is $\nu_{21}=1420.406~\mathrm{MHz}$, and $H(z)$ is the Hubble parameter. The quantity $\Omega_{\rm HI}(z)$ is the ratio of the comoving H\,{\sc i} mass density to the present critical density $\rho_{\rm c,0}$.

The observed line frequency, $\nu=\nu_{21}/(1+z)$, gives the redshift of the source. In a spatially flat universe, $r(z)=(1+z)D_A(z)$ converts an angular separation into a transverse comoving separation, while $r_\nu=c(1+z)^2/H(z)$ is the radial comoving distance per unit interval in the dimensionless frequency, $\lvert{\rm d}(\nu/\nu_{21})\rvert$. Writing the Fourier coordinates conjugate to angular position and dimensionless frequency as $q=rk_\perp$ and $y=r_\nu k_\parallel$, respectively, the signal covariance is~\cite{Bull:2014rha,Pan:2025hbr}
\begin{equation}\label{eq:2}
\begin{aligned} C^{\rm S}(q,y)={}&\frac{\bar T_{\rm b}^2(z_i)}{r^2r_\nu}\left[b_{\rm HI}(z_i)+f(z_i)\mu^2\right]^2\\ &{}\times\exp\!\left[-k^2\mu^2\sigma_{\rm NL}^2\right]P_{\rm m}(k,z_i). \end{aligned}
\end{equation}

Here, $k^2=k_\perp^2+k_\parallel^2$ and $\mu=k_\parallel/k$. The linear bias $b_{\rm HI}$ relates H\,{\sc i} fluctuations to matter fluctuations~\cite{Villaescusa-Navarro:2018vsg}. Line-of-sight peculiar velocities change the observed redshift and introduce a factor $[b_{\rm HI}+f\mu^2]^2$ in the power spectrum~\cite{Kaiser:1987qv}, where $f={\rm d}\ln D/{\rm d}\ln a$ and $D$ is the linear growth factor. We adopt the fiducial scale $\sigma_{\rm NL}=7~\mathrm{Mpc}$~\cite{Bull:2014rha}.

\subsection{Thermal noise and instrumental response}\label{sec:noise}

For a single-dish survey with identical dishes, the thermal noise depends on the system temperature and the integration time per angular resolution element. Expressed in the same angular and frequency coordinates as Eq.~\eqref{eq:2}, and accounting for the finite resolution, the noise covariance is~\cite{Bull:2014rha,Pan:2024xoj}

\begin{equation}\label{eq:3}
C^{\rm N}_{\rm SD}(q,y)=\frac{T_{\rm sys}^2\,U_{\rm bin}\, B_\perp^{-2}(q)B_\parallel^{-1}(y)}{n_{\rm pol}\,t_{\rm tot}\,\Delta\nu\,N_{\rm beam}\,N_{\rm dish}},
\end{equation}
where $N_{\rm dish}$ and $N_{\rm beam}$ are the number of dishes and the number of simultaneous beams per dish, respectively, and $n_{\rm pol}=2$ is the number of independent polarization channels. The total effective observing time is $t_{\rm tot}$, and $\Delta\nu$ is the frequency bandwidth of a redshift bin. Defining $\Delta\tilde{\nu}=\Delta\nu/\nu_{21}$ and taking $S_{\rm area}$ to be the effective survey area in $\mathrm{sr}$, we obtain the volume factor in angular and frequency coordinates, $U_{\rm bin}=S_{\rm area}\Delta\tilde{\nu}$. The corresponding comoving volume is approximately $r^2r_\nu U_{\rm bin}$.

For a Gaussian response, the radial and transverse beam functions~\cite{Bull:2014rha} are
\begin{equation}\label{eq:4}
\begin{aligned} B_\parallel(y)&=\exp\!\left[-\frac{(y\,\delta\nu/\nu_{21})^2}{16\ln 2}\right],\\ B_\perp(q)&=\exp\!\left[-\frac{(q\,\theta_{\rm FWHM})^2}{16\ln 2}\right], \end{aligned}
\end{equation}
where $\delta\nu$ is the width of a single frequency channel, $D_{\rm dish}$ is the effective aperture,  $\theta_{\rm FWHM}=\lambda/D_{\rm dish}$, and $\lambda=c/\nu$ is the observing wavelength.

For the Tianlai cylinder interferometer, the baseline distribution and the effective collecting area determine the transverse response. Denoting the baseline length in units of the wavelength by $u=q/(2\pi)$ and the baseline density in the $uv$ plane by $n(u)$, we can express the noise covariance as~\cite{Bull:2014rha,Xu:2014bya}
\begin{equation}\label{eq:5}
C^{\rm N}_{\rm INT}(q,y)=\frac{T_{\rm sys}^2U_{\rm bin}}{n_{\rm pol}\,t_{\rm tot}\,\Delta\nu}\frac{\lambda^4 B_\parallel^{-1}(y)}{N_{\rm beam}(A_{\rm eff}\theta_{\rm b})^2 n(u)}.
\end{equation}

Here, $A_{\rm eff}$ is the effective area of one receiving element, and $\theta_{\rm b}$ is the angular scale characterizing the width of the primary beam. A larger number of baselines sampling the same transverse mode increases $n(u)$ and hence reduces the thermal noise.

For the single-dish surveys considered here, the system temperature includes receiver noise and sky emission. For SKA1-Mid, it also includes ground spill-over. The sky temperature has contributions from the CMB and Galactic emission, and we model it as~\cite{SKA:2018ckk,Wu:2021vfz}
\begin{equation}\label{eq:6}
T_{\rm sky}(\nu)=2.73~{\rm K}+25~{\rm K}\left(\frac{408~{\rm MHz}}{\nu}\right)^{2.75}.
\end{equation}

The constant term is the CMB temperature, and the power-law term describes Galactic emission. As the observing redshift increases, the line shifts to lower frequencies and the Galactic contribution to the system temperature increases.

We adopt a receiver temperature of 20 K for both the main FAST dish and the auxiliary 40-m antennas~\cite{Pan:2024xoj}. The system temperature of each is therefore
\begin{equation}\label{eq:7}
T_{\rm sys,FAST}(\nu)=T_{\rm sys,40m}(\nu)=20~{\rm K}+T_{\rm sky}(\nu).
\end{equation}

For SKA1-Mid, the frequency-dependent receiver noise temperature is $T_{\rm rec,SKA}(\nu)=15~{\rm K}+30~{\rm K}\,(\nu/{\rm GHz}-0.75)^2$~\cite{SKA:2018ckk}. Including ground spill-over and sky emission gives the total system temperature
\begin{equation}\label{eq:8}
T_{\rm sys,SKA}(\nu)=T_{\rm rec,SKA}(\nu)+T_{\rm spl}+T_{\rm sky}(\nu),
\end{equation}
where $T_{\rm spl}=3~\mathrm{K}$ is the ground spill-over temperature.

For the future full-scale Tianlai cylinder array, we adopt a total system temperature of $T_{\rm sys}=90~\mathrm{K}$ throughout the survey band~\cite{Tianlai:2020ktq}.

\subsection{Residual foregrounds}\label{sec:foreground}

Radio foregrounds include Galactic synchrotron emission, Galactic and extragalactic free--free emission, and extragalactic point sources~\cite{Santos:2004ju}. Their spectra are generally smoother than the cosmological 21 cm brightness temperature fluctuations. This difference in frequency dependence can be used for foreground separation~\cite{Spinelli:2021emp}. We write the foreground power remaining after cleaning as~\cite{Santos:2004ju,Bull:2014rha}
\begin{equation}\label{eq:9}
C^{\rm F}(q,y)=\epsilon_{\rm FG}^2\sum_X A_X\left(\frac{\ell_{\rm p}}{2\pi q}\right)^{n_X}\left(\frac{\nu_{\rm p}}{\nu_i}\right)^{m_X}.
\end{equation}

The sum runs over the foreground components listed in Table~\ref{tab:fg}. For each component, $A_X$, $n_X$, and $m_X$ characterize its amplitude, angular scale dependence, and frequency dependence, respectively; $\nu_i$ is the observing frequency at the center of the redshift bin. We take the reference multipole and frequency to be $\ell_{\rm p}=1000$ and $\nu_{\rm p}=130~\mathrm{MHz}$. The residual brightness temperature amplitude is described by $\epsilon_{\rm FG}$~\cite{Wu:2021vfz,Pan:2024xoj}, for which we adopt $\epsilon_{\rm FG}=10^{-6}$.

\begin{table}[tbp]
\caption{Residual foreground model parameters. The reference multipole and frequency are 1000 and 130 MHz, respectively~\cite{Santos:2004ju,Pan:2024xoj}.}\label{tab:fg}
\centering
\small
\renewcommand{\arraystretch}{1.25}
\setlength{\arrayrulewidth}{0.65pt}
\setlength{\doublerulesep}{1.6pt}
\setlength{\tabcolsep}{2pt}
\begin{tabular*}{\linewidth}{@{\extracolsep{\fill}}lccc@{}}
\hline\hline
{\bfseries\boldmath Foreground component} & {\bfseries\boldmath $A_X/\mathrm{mK}^2$} & {\bfseries\boldmath $n_X$} & {\bfseries\boldmath $m_X$} \\
\hline
Extragalactic point sources & 57.0 & 1.1 & 2.07 \\
Extragalactic free--free & 0.014 & 1.0 & 2.10 \\
Galactic synchrotron & 700 & 2.4 & 2.80 \\
Galactic free--free & 0.088 & 3.0 & 2.15 \\
\hline\hline
\end{tabular*}
\end{table}

\subsection{Instrument parameters and survey configurations}\label{sec:surveys}

We adopt the same total effective observing time of $10\,000~\mathrm{h}$ for all four surveys. SKA1-Mid and the FAST core array configurations are modeled in single-dish auto-correlation mode, and the future full-scale Tianlai cylinder array in interferometric mode~\cite{Santos:2015gra,Xu:2014bya}. Table~\ref{tab:surveys} lists the redshift ranges, receiving elements, and thermal noise assumptions for the four configurations.

The FAST core array uses a main dish with an illuminated aperture of 300 m~\cite{Nan:2011um} for a wide-band survey extending to $z=2.5$. The main dish and either six or 24 auxiliary 40-m antennas observe the same sky area. Each dish is modeled with 19 beams and a receiver temperature of 20 K~\cite{Pan:2024xoj}. We adopt the effective area of $8100~\mathrm{deg}^2$ of the FAST wide-band survey~\cite{Pan:2024xoj}.

We model SKA1-Mid in Band 1 as an equivalent single-dish survey~\cite{Bull:2015esa} with 197 dishes, all taken to have a diameter of 15 m, covering $0.35\leq z\leq3.00$ over $20\,000~\mathrm{deg}^2$~\cite{SKA:2018ckk,Pan:2024xoj}.

For the future full-scale Tianlai array, we consider eight $120\times15~\mathrm{m}$ cylindrical reflectors, each with 256 dual-polarization feeds~\cite{Xu:2014bya}. Following the power spectrum forecasts from the Tianlai collaboration, we adopt $S_{\rm area}=10\,000~\mathrm{deg}^2$ and an effective system temperature of 90 K throughout the band~\cite{Tianlai:2020ktq}. The redshift range is $0.49\leq z\leq2.55$.

To compare the expected performance of different radio telescopes and facilitate comparisons with previous results, we adopt the survey configurations considered in previous 21 cm IM forecast studies~\cite{Xu:2014bya,Wu:2022jkf,Pan:2024xoj}. For the FAST core array, we consider its early and intermediate stages, in which the main FAST dish is combined with 6 and 24 auxiliary 40-m dishes, respectively~\cite{Pan:2024xoj}. According to the FAST Phase II upgrade plan, a total of 64 auxiliary 40-m dishes will be constructed within a radius of 30 km around FAST to further enhance its observational capabilities~\cite{Jiang:2025FAST}. For SKA1-Mid, we adopt the full design configuration (AA4) consisting of 197 dishes~\cite{SKA:2018ckk}. Due to funding constraints, the current construction target is an array of 144 dishes (AA*)~\cite{SKAO:2026Array}. For Tianlai, we consider the future full-scale cylinder array consisting of eight $120\times15~\mathrm{m}$ cylindrical reflectors~\cite{Xu:2014bya}. The Tianlai cylinder pathfinder array consists of three $40\times15~\mathrm{m}$ cylindrical reflectors, mainly used for 21 cm IM observations and fast radio burst (FRB) searches~\cite{Tianlai:2020ktq}. In Phase II, three additional $20\times15~\mathrm{m}$ cylindrical reflectors have been constructed, two of which are located approximately 9 km away from the pathfinder array and are primarily used for precise FRB localization~\cite{Ansari:2026gpl}. These long baselines make only a limited contribution to measurements of large-scale structure with 21 cm IM.

\begin{table*}[tbp]
\caption{Instrument configurations and observing assumptions for the four 21 cm surveys.}\label{tab:surveys}
\centering
\small
\renewcommand{\arraystretch}{1.40}
\setlength{\tabcolsep}{4pt}
\begin{ruledtabular}
\begin{tabular*}{\linewidth}{@{\extracolsep{\fill}}lcccc@{}}
{\bfseries\boldmath Parameter} & {\bfseries\boldmath SKA1-Mid} & {\bfseries\boldmath FAST+$6\times40$ m} & {\bfseries\boldmath FAST+$24\times40$ m} & {\bfseries\boldmath Tianlai} \\
\hline
Observing mode & Single dish & Single dish & Single dish & Cylinder interferometer \\
Redshift range & 0.35--3 & 0--2.5 & 0--2.5 & 0.49--2.55 \\[3pt]
Receiving elements & 197 dishes & \makecell[c]{1 FAST\\[2pt]$+$ 6 dishes (40 m)} & \makecell[c]{1 FAST\\[2pt]$+$ 24 dishes (40 m)} & 8 cylinders \\[3pt]
Aperture or cylinder size (m) & 15 & 300 and 40 & 300 and 40 & $120\times15$ \\[2pt]
Beams or feeds & 1 beam per dish & 19 beams per dish & 19 beams per dish & \makecell[c]{256 dual-polarization\\[2pt]feeds per cylinder} \\[3pt]
Survey area ($\mathrm{deg}^2$) & 20000 & 8100 & 8100 & 10000 \\
Total observing time (h) & 10000 & 10000 & 10000 & 10000 \\
Total system temperature (K) & Eq.~\eqref{eq:8} & $20+T_{\rm sky}$ & $20+T_{\rm sky}$ & 90 \\
\end{tabular*}
\end{ruledtabular}
\end{table*}

The characteristic transverse scales set by the sky coverage and angular resolution illustrate the differences between the modes accessible to the survey configurations~\cite{Bull:2014rha}:
\begin{equation}\label{eq:11}
k_{\perp,\min}^{\rm area}\simeq\frac{2\pi}{r\sqrt{S_{\rm area}}},\qquad k_{\perp,\max}^{\rm beam}\sim\frac{2\pi D_{\rm dish}}{r\lambda}.
\end{equation}

A larger effective survey area allows a single-dish survey to sample smaller transverse wavenumbers. A larger aperture increases the upper transverse wavenumber set by the beam in Eq.~\eqref{eq:11}. For an interferometer, the shortest physical baseline $d_{\min}$ gives $k_{\perp,\min}\simeq2\pi d_{\min}/[\lambda r(z)]$. The comoving scale sampled by a given baseline changes with redshift, so the sensitivity of the same array to the acoustic scale also varies with redshift~\cite{Xu:2014bya}.

\subsection{Fisher matrix and compressed observables}\label{sec:fisher}

The statistical weight of each Fourier mode is set by its total covariance. For an individual dish or a single-dish survey consisting of identical dishes, we add the signal, thermal noise, and residual foreground contributions~\cite{Bull:2014rha} to obtain
\begin{equation}\label{eq:12}
C^{\rm tot}(q,y)=C^{\rm S}(q,y)+C^{\rm N}(q,y)+C^{\rm F}(q,y).
\end{equation}

The main FAST dish and the auxiliary 40-m antennas measure brightness temperature fluctuations over the same sky area. For modes observed by both, we assume independent thermal noise for the different receivers and combine the two noise contributions with inverse-variance weighting. The signal and the common foreground enter the total covariance only once~\cite{Pan:2024xoj}, giving
\begin{equation}\label{eq:13}
C^{\rm tot}=C^{\rm S}+\left[\left(C^{\rm N}_{\rm FAST}\right)^{-1}+\left(C^{\rm N}_{\rm ant}\right)^{-1}\right]^{-1}+C^{\rm F}.
\end{equation}

We calculate the Fisher information from the Fourier modes in the Gaussian approximation~\cite{Bull:2014rha,Pan:2024xoj}. For two parameters $p_i$ and $p_j$, this gives
\begin{equation}\label{eq:14}
F_{ij}=\frac{U_{\rm bin}}{2}\int\frac{\mathrm{d}^2q\,\mathrm{d}y}{(2\pi)^3}\frac{\partial\ln C^{\rm tot}(q,y)}{\partial p_i}\frac{\partial\ln C^{\rm tot}(q,y)}{\partial p_j}.
\end{equation}

By marginalizing over the other parameters in the Fisher matrix, we obtain the forecast errors on $D_A(z)$, $H(z)$, and $f\sigma_8(z)$ and their covariance in each redshift bin. We then construct mock data based on the fiducial cosmology and use the corresponding covariance matrices in the cosmological parameter estimation.

\subsection{Cosmological models and parameter estimation}\label{sec:models}
We consider four spatially flat cosmological models within general relativity. For a dark energy EoS $w(z)$, the energy conservation equation and the Friedmann equation give~\cite{Peebles:2002gy}
\begin{equation}\label{eq:15}
\begin{aligned} H^2(z)=\frac{8\pi G}{3}\Bigg[&\rho_{\rm b}(z)+\rho_{\rm c}(z)+\rho_\nu(z)+\rho_\gamma(z)\\ &+\rho_{\rm de,0}\exp\!\left(3\int_0^z\frac{1+w(z')}{1+z'}\,\mathrm{d}z'\right)\Bigg]. \end{aligned}
\end{equation}

The terms include the contributions from baryons, cold dark matter, neutrinos, photons, and dark energy. Here $\Omega_{\rm m}$ is the present matter density parameter, and $\sigma_{8}$ is the present root-mean-square amplitude of matter density fluctuations on a scale of $8h^{-1}~\mathrm{Mpc}$, where $h=H_0/(100~\mathrm{km\,s^{-1}\,Mpc^{-1}})$.
The EoS of PEDE is~\cite{Li:2019yem}
\begin{equation}\label{eq:16}
w_{\rm PEDE}(z)=-1-\frac{1+\tanh[\log_{10}(1+z)]}{3\ln 10}.
\end{equation}

The EoS of GEDE is given by~\cite{Li:2020ybr,Sharma:2025qmv}
\begin{equation}\label{eq:17}
w_{\rm GEDE}(z)=-1-\frac{\Delta}{3\ln 10}\left\{1+\tanh\left[\Delta\log_{10}\left(\frac{1+z}{1+z_t}\right)\right]\right\}.
\end{equation}
Here, $\Delta$ is a free parameter governing the evolution of dark energy, and the transition redshift $z_t$ is determined by the condition $\rho_{\rm de}(z_t)=\rho_{\rm m}(z_t)$.
The MEDE model allows the EoS to cross $w=-1$ and is parameterized as~\cite{Li:2026hwq}
\begin{equation}\label{eq:18}
w_{\rm MEDE}(z)=-1-\Delta\tanh\left[\ln\left(\frac{1+z}{1+z_t}\right)\right].
\end{equation}
Here, $\Delta$ and $z_t$ are two free parameters characterizing the amplitude of the EoS variation and the transition redshift, respectively.

For the 21 cm analysis, we adopt uniform priors on the five base cosmological parameters: $H_0\in[50,80]~\mathrm{km\,s^{-1}\,Mpc^{-1}}$, $\Omega_{\rm m}\in[0,0.7]$, $\Omega_{\rm b}\in[0.03,0.07]$, $\sigma_8\in[0,2]$, and $n_s\in[0.8,1.2]$. For the additional parameters in the GEDE and MEDE models, we adopt a uniform prior of $\Delta\in[-2,3]$ for both models and $z_t\in[0,2]$ for MEDE. For comparison, we use the CMB data from the Planck low-multipole temperature and polarization likelihoods~\cite{Planck:2019nip}, the NPIPE CamSpec high-multipole spectra~\cite{Efstathiou:2019mdh,Rosenberg:2022sdy}, and the combined ACT and Planck lensing measurements~\cite{Carron:2022eyg,ACT:2023dou}, together with DESI DR2 BAO~\cite{DESI:2025zgx} and PantheonPlus SN data~\cite{Brout:2022vxf}. We label this data combination as CBS. We use the modified version of \texttt{CAMB}~\cite{Lewis:1999bs} to calculate the cosmological observables and employ the \texttt{Cobaya} package~\cite{Torrado:2020dgo} to perform the Markov chain Monte Carlo (MCMC) analysis. We adopt the Gelman-Rubin criterion $R-1<0.01$ to ensure the convergence of the chains and use the \texttt{GetDist} package~\cite{Lewis:2019xzd} to analyze the MCMC samples.

\section{Results and discussion}\label{sec:results}

\begin{figure*}[tbp]
\centering
\includegraphics[width=\linewidth]{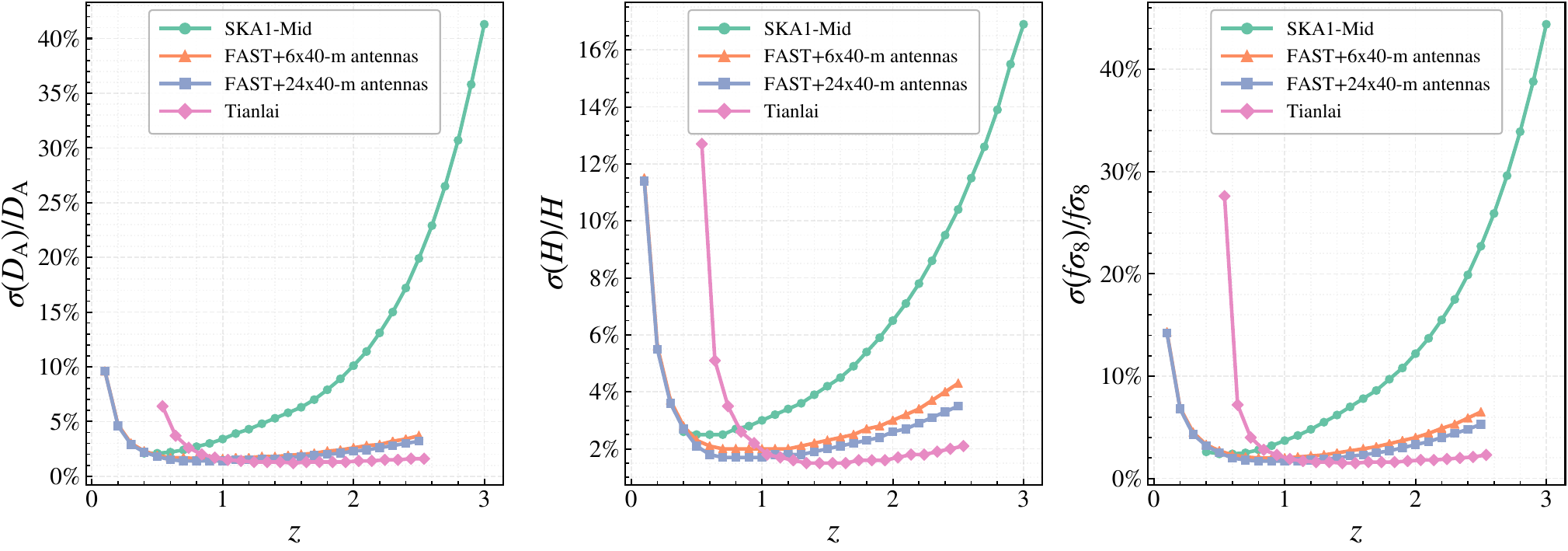}
\caption{Forecast relative errors on $D_A(z)$, $H(z)$, and $f\sigma_8(z)$ for the four 21 cm surveys.}\label{fig1}
\end{figure*}

\begin{table*}[tbp]
\caption{The absolute errors ($1\sigma$) of the cosmological parameters. Here, $H_0$ is in units of $\mathrm{km\,s^{-1}\,Mpc^{-1}}$.}\label{tab3}
\centering
\small
\renewcommand{\arraystretch}{1.25}
\setlength{\tabcolsep}{3pt}
\begin{minipage}{0.7\textwidth}
\begin{ruledtabular}
\begin{tabular}{lccccc}
{\bfseries\boldmath Data} & {\bfseries\boldmath $\sigma(\Omega_{\rm m})$} & {\bfseries\boldmath $\sigma(H_0)$} & {\bfseries\boldmath $\sigma(\sigma_{8})$} & {\bfseries\boldmath $\sigma(\Delta)$} & {\bfseries\boldmath $\sigma(z_t)$} \\
\hline
\multicolumn{6}{l}{\textbf{$\bm{\Lambda}$CDM}} \\
CBS & 0.00351 & 0.272 & 0.00507 & --- & --- \\
SKA1-Mid & 0.00816 & 0.673 & 0.00600 & --- & --- \\
FAST+$6\times40$ m & 0.00528 & 0.382 & 0.00456 & --- & --- \\
FAST+$24\times40$ m & 0.00420 & 0.321 & 0.00375 & --- & --- \\
Tianlai & 0.00362 & 0.274 & 0.00339 & --- & --- \\
\hline
\multicolumn{6}{l}{\textbf{PEDE}} \\
CBS & 0.00359 & 0.331 & 0.00522 & --- & --- \\
SKA1-Mid & 0.00863 & 0.777 & 0.00642 & --- & --- \\
FAST+$6\times40$ m & 0.00503 & 0.392 & 0.00452 & --- & --- \\
FAST+$24\times40$ m & 0.00418 & 0.349 & 0.00380 & --- & --- \\
Tianlai & 0.00354 & 0.304 & 0.00341 & --- & --- \\
\hline
\multicolumn{6}{l}{\textbf{GEDE}} \\
CBS & 0.00536 & 0.609 & 0.00870 & 0.172 & --- \\
SKA1-Mid & 0.00911 & 0.906 & 0.00848 & 0.299 & --- \\
FAST+$6\times40$ m & 0.00534 & 0.510 & 0.00490 & 0.179 & --- \\
FAST+$24\times40$ m & 0.00447 & 0.440 & 0.00409 & 0.155 & --- \\
Tianlai & 0.00463 & 0.610 & 0.00344 & 0.236 & --- \\
\hline
\multicolumn{6}{l}{\textbf{MEDE}} \\
CBS & 0.00555 & 0.578 & 0.00826 & 0.153 & 0.135 \\
SKA1-Mid & 0.0167 & 1.10 & 0.00995 & 0.306 & 0.527 \\
FAST+$6\times40$ m & 0.00936 & 0.666 & 0.00533 & 0.169 & 0.523 \\
FAST+$24\times40$ m & 0.00845 & 0.605 & 0.00456 & 0.157 & 0.499 \\
Tianlai & 0.0144 & 1.24 & 0.00392 & 0.237 & 0.498 \\
\end{tabular}
\end{ruledtabular}
\end{minipage}
\end{table*}

\begin{figure*}[tbp]
\centering
\includegraphics[width=\linewidth]{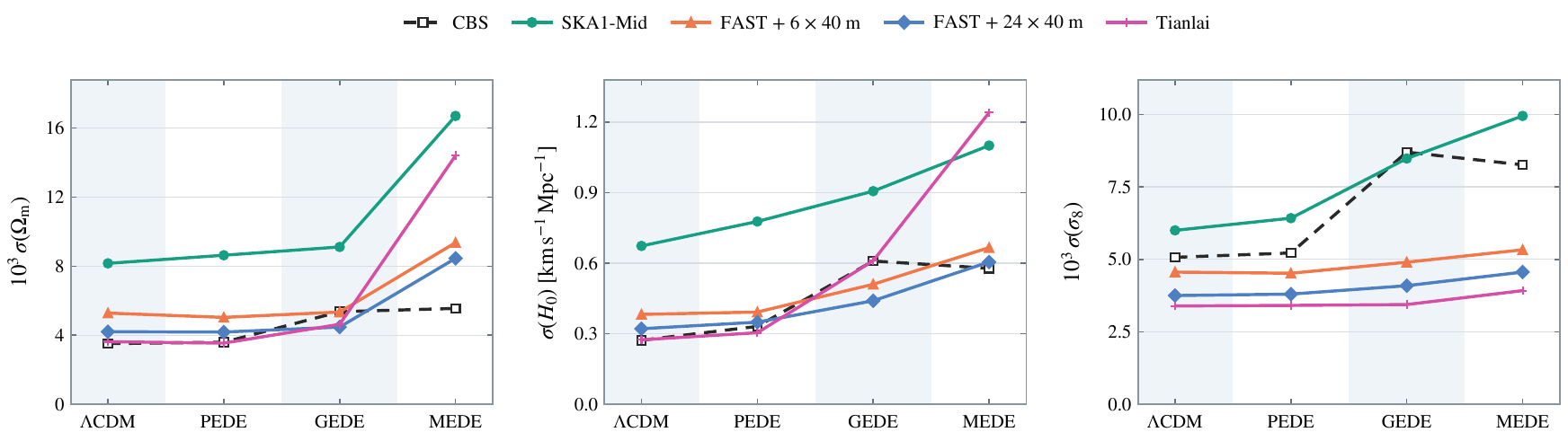}
\caption{Posterior standard deviations of $\Omega_{\rm m}$, $H_0$, and $\sigma_{8}$ from different data sets in the four models. For display, we multiply the values in the first and third panels by $10^3$.}\label{fig2}
\end{figure*}

\begin{figure}[!htp]
\centering
\includegraphics[width=0.47\textwidth]{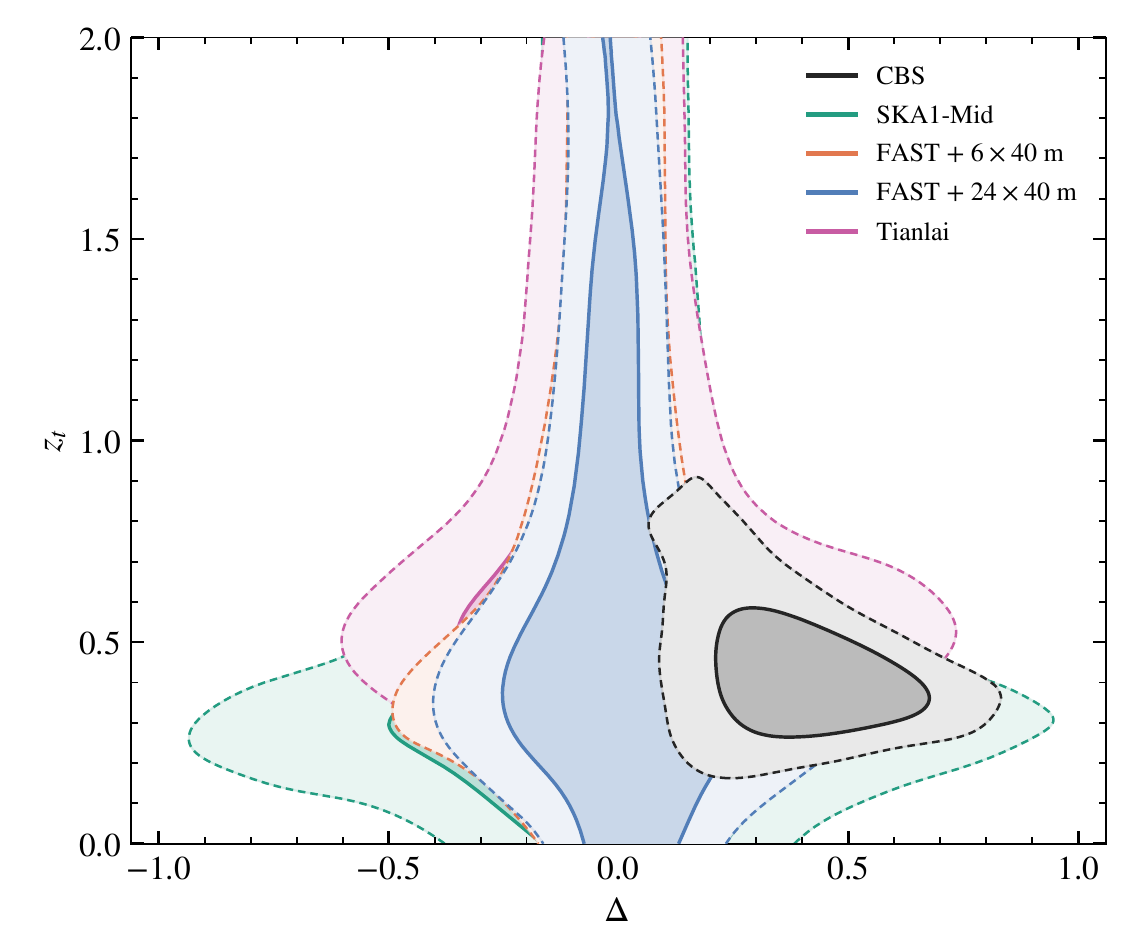}
\caption{Two-dimensional marginalized contours for $\Delta$--$z_t$ obtained from different data.}
\label{fig3}
\end{figure}

In this section, we discuss the potential of the four 21 cm IM surveys for measuring cosmological parameters and exploring the dynamical nature of dark energy. In Fig.~\ref{fig1}, we show the forecast relative errors on $D_A(z)$, $H(z)$, and $f\sigma_8(z)$ from the four 21 cm IM surveys. In Fig.~\ref{fig2}, we compare the constraints on $H_0$, $\Omega_{\rm m}$, and $\sigma_8$ from the four 21 cm IM surveys and the CBS data in the $\Lambda$CDM, PEDE, GEDE, and MEDE models. The specific errors on the cosmological parameters are summarized in Table~\ref{tab3}. In Fig.~\ref{fig3}, we show the two-dimensional marginalized contours in the $\Delta$--$z_t$ plane for the MEDE model.

In Fig.~\ref{fig1}, we can observe that the relative errors on the three observables exhibit similar redshift dependence for each of the four 21 cm IM surveys. At high redshifts, Tianlai performs best, achieving percent-level precision on all three observables, while SKA1-Mid performs worst. The measurement errors from SKA1-Mid increase rapidly with redshift, mainly because the small dish diameter in single-dish mode leads to poor angular resolution at high redshifts, resulting in a considerable loss of information from transverse modes. In contrast, Tianlai operates in interferometric mode, and its dense baseline distribution enables efficient measurements of the 21 cm signal on various scales at intermediate and high redshifts. However, at low redshifts, the largest transverse comoving scale accessible to an interferometer is limited by its shortest baseline, leading to relatively poor measurement precision for Tianlai at $z\sim0.5$--$1$. Both FAST core array configurations can precisely measure the three observables over a wide redshift range, mainly owing to the large effective aperture and high sensitivity of the main FAST dish. It is interesting to note that increasing the number of auxiliary 40-m dishes from 6 to 24 only moderately improves the measurement precision of the three observables. This is because the main FAST dish provides high-resolution measurements in both configurations, while the additional dishes mainly reduce the thermal noise, with the survey volume and the associated sample variance remaining unchanged.

Next, we show the absolute errors on $H_0$, $\Omega_{\rm m}$, and $\sigma_8$ in Fig.~\ref{fig2} and summarize the corresponding results in Table~\ref{tab3}. For $H_0$ and $\Omega_{\rm m}$, we find that Tianlai gives the tightest constraints among the four 21 cm IM surveys in both the $\Lambda$CDM and PEDE models, while SKA1-Mid gives the loosest constraints, in agreement with the results shown in Fig.~\ref{fig1}. In particular, in the $\Lambda$CDM model, the Tianlai data alone can achieve $\sigma(H_0)=0.274~\mathrm{km\,s^{-1}\,Mpc^{-1}}$ and $\sigma(\Omega_{\rm m})=0.00362$, comparable to the constraints from the current high-precision CBS data, demonstrating the great potential of future 21 cm IM surveys for precision cosmology. However, when we further consider the GEDE and MEDE models with additional dynamical dark energy parameters, the constraints on these two parameters from Tianlai become significantly weaker. In particular, in the MEDE model, the constraint on $H_0$ from Tianlai is even weaker than that from SKA1-Mid. This can be attributed to the relatively poor measurement precision of Tianlai at $z\sim0.5$--$1$ (see Fig.~\ref{fig1}), where dark energy becomes increasingly important in the evolution of the universe. Observations in this redshift range are thus particularly important for constraining the dynamical properties of dark energy. In contrast, FAST+$24\times40$ m can precisely measure the expansion history of the universe over a wide redshift range and thus gives the tightest constraints on $H_0$ and $\Omega_{\rm m}$ in both the GEDE and MEDE models among the four surveys.

For $\sigma_8$, we find that the relative constraining power of the four 21 cm IM surveys is largely independent of the dark energy model. This is because the constraints on $\sigma_8$ from 21 cm IM mainly come from the measurements of $f\sigma_8(z)$. The dynamical properties of dark energy affect the growth of matter perturbations mainly through the late-time expansion history of the universe, whereas $\sigma_8$ directly characterizes the amplitude of matter density fluctuations. Thus, measurements of $f\sigma_8(z)$ at different redshifts can effectively constrain $\sigma_8$. As shown in Fig.~\ref{fig1}, Tianlai has a clear advantage in measuring $f\sigma_8(z)$ over most of its redshift range and hence gives the tightest constraints on $\sigma_8$ in all four cosmological models, with forecast errors of $0.0034$--$0.0039$. In particular, in the GEDE and MEDE models, Tianlai can constrain $\sigma_8$ with more than twice the precision of CBS. These results demonstrate the great potential of future 21 cm IM surveys for precisely measuring the growth of cosmic structure.

Finally, we further discuss the constraints on $\Delta$ and $z_t$ in the MEDE model from the four 21 cm IM surveys. In Fig.~\ref{fig3}, we find that FAST+$24\times40$ m gives the tightest constraint on $\Delta$ among the four 21 cm IM surveys, i.e., $\sigma(\Delta)=0.157$, comparable to the value of $0.153$ from CBS. As discussed above, FAST+$24\times40$ m achieves high measurement precision not only at high redshifts but also at $z\sim0.5$--$1$, enabling it to effectively constrain the amplitude of the dark energy EoS evolution. Tianlai and SKA1-Mid have relatively poor measurement precision at low and high redshifts, respectively, and thus give weaker constraints on $\Delta$. For the transition redshift $z_t$, we find that all four 21 cm IM surveys give considerably weaker constraints than CBS. As shown in Fig.~\ref{fig3}, there is a clear degeneracy between $\Delta$ and $z_t$ around $\Delta\sim0$, with the confidence regions extending along the $z_t$ direction. As $\Delta$ approaches zero, the dark energy EoS approaches $-1$, and different values of $z_t$ lead to very similar dark energy evolution histories. Therefore, under the fiducial $\Lambda$CDM cosmology adopted in this work, the mock 21 cm IM data mainly constrain the deviation of the dark energy EoS from $-1$ and are less sensitive to the transition redshift. Combining future 21 cm IM data with other low-redshift cosmological observations is expected to further improve the precision of measurements of the dynamical properties of dark energy.

\section{Conclusions}\label{sec:conclusions}

In this work, we investigate the potential of 21 cm IM surveys with SKA1-Mid, FAST+$6\times40$ m, FAST+$24\times40$ m, and the future full-scale Tianlai cylinder array for probing the nature of dark energy. We forecast the cosmological parameter constraints from the four surveys in the $\Lambda$CDM, PEDE, GEDE, and MEDE models and compare them with those from the current high-precision CBS data.

We find that Tianlai gives the tightest constraints on $H_0$ and $\Omega_{\rm m}$ among the four surveys in the $\Lambda$CDM and PEDE models. In the $\Lambda$CDM model, Tianlai can achieve $\sigma(H_0)=0.274~\mathrm{km\,s^{-1}\,Mpc^{-1}}$ and $\sigma(\Omega_{\rm m})=0.00362$, comparable to the constraints from CBS. When we consider the GEDE and MEDE models with additional degrees of freedom in dark energy, the constraints on $H_0$ and $\Omega_{\rm m}$ from Tianlai become considerably weaker. In both models, FAST+$24\times40$ m gives the tightest constraints on these two parameters, owing to its precise measurements of the cosmic expansion history over a wide redshift range. For $\sigma_8$, Tianlai gives the tightest constraints in all four models, achieving more than twice the precision of CBS in the GEDE and MEDE models. In the MEDE model, FAST+$24\times40$ m can constrain the amplitude of the dark energy EoS evolution to a precision of $\sigma(\Delta)=0.157$, comparable to that from CBS. Owing to the strong degeneracy between $\Delta$ and $z_t$ under the fiducial $\Lambda$CDM cosmology, the transition redshift $z_t$ is poorly constrained by all four surveys.

Our study demonstrates the great potential of future 21 cm IM surveys for precisely measuring cosmological parameters and probing the nature of dark energy. In the future, combining 21 cm IM data from different radio telescopes with CMB data from the next-generation Simons Observatory~\cite{SimonsObservatory:2018koc}, as well as BAO, weak gravitational lensing, and SN data from large-scale optical surveys such as Euclid~\cite{Euclid:2024yrr} and LSST~\cite{LSSTDarkEnergyScience:2018jkl,LSST:2008ijt}, is expected to further break the degeneracies between cosmological parameters and improve the constraints on the dynamical properties of dark energy, thereby deepening our understanding of the nature of dark energy.

\section*{Acknowledgments}
We thank Sheng-Han Zhou for helpful discussions. This work was supported by the National SKA Program of China (Grants Nos. 2022SKA0110200 and 2022SKA0110203), the National Natural Science Foundation of China (Grants Nos. 12533001, 12575049, and 12473001), and the 111 Project (Grant No. B16009). OpenAI's ChatGPT and Codex (GPT-6.2 Astra) were used to improve the language of the manuscript, cross-check algebraic calculations and derivations, and assist with code modification and numerical checks. The authors take full responsibility for the scientific content and conclusions of this work. 

\bibliography{main}
\end{document}